\documentclass[aps,pre,10pt,twocolumn,superscriptaddress,nofootinbib,longbibliography]{revtex4-2}

\usepackage[T1]{fontenc}
\usepackage[utf8]{inputenc}
\usepackage{lmodern}
\usepackage{amsmath,amssymb,amsthm,mathtools}
\usepackage{braket}
\usepackage{bm}
\usepackage{booktabs}
\usepackage{microtype}
\usepackage[colorlinks=true,linkcolor=blue,citecolor=blue,urlcolor=blue]{hyperref}
\newtheorem{theorem}{Theorem}
\newtheorem{lemma}[theorem]{Lemma}
\newtheorem{proposition}[theorem]{Proposition}
\newtheorem{corollary}[theorem]{Corollary}
\theoremstyle{definition}

\theoremstyle{remark}
\newtheorem{remark}[theorem]{Remark}

\DeclareMathOperator{\Tr}{Tr}
\DeclareMathOperator{\diag}{diag}
\DeclareMathOperator{\meas}{meas}
\newcommand{\Id}{\mathbb I}
\newcommand{\bbC}{\mathbb C}
\newcommand{\bbP}{\mathbb P}
\newcommand{\calA}{\mathcal A}
\newcommand{\calF}{\mathcal F}
\newcommand{\Dt}{D_{\mathrm{tr}}}
\newcommand{\gS}{\gamma_S}
\newcommand{\gB}{\gamma_B}
\newcommand{\etaeig}{\eta_{\mathrm{eig}}}
\newcommand{\av}[1]{\overline{#1}}
\newcommand{\norm}[1]{\left\lVert #1\right\rVert}
\newcommand{\abs}[1]{\left\lvert #1\right\rvert}
\newcommand{\HS}{\mathrm{HS}}
\newcommand{\op}{\mathrm{op}}
\newcommand{\parity}{\mathcal P}

\begin{document}

\title{Gibbs Thermalisation from Random-Regular Energy-Preserving Dynamics}
\author{Piotr {\'C}wikli{\'n}ski}
\email{piotr.cwiklinski@ug.edu.pl}
\affiliation{International Centre for Theory of Quantum Technologies, University of Gda{\'n}sk, ul. prof. Marii Janion 7, 80-309 Gda\'nsk, Poland}
\date{\today}

\begin{abstract}
A system coupled to a thermal bath is expected to lose the information
about its initial state and approach equilibrium. We ask when this happens
under sparse autonomous dynamics which preserves the bare energy exactly.
We consider fermionic modes grouped into resonant energy shells, with
number-conserving hopping inside each shell and a bath initially prepared
in its Gibbs state. The reduced dynamics is then a thermal operation at
every time. We show that, for a subsystem of fixed size, thermalisation
of every physical initial state is equivalent to the vanishing of its
time-averaged one-particle return weight. The trace-distance estimate
is uniform over parity-even inputs, including non-Gaussian states, with a
prefactor independent of the subsystem size and temperature. Using
fermionic channel representations and a Gaussian covariance inequality,
we obtain a smaller constant for a tracial bath and for Gaussian inputs.
Eigenvector delocalisation gives a sufficient
condition which applies to clean chains and cycles and, with high
probability, to random regular graphs of fixed degree. The target is the
Gibbs state of the bare subsystem Hamiltonian. The result concerns return
to this state for typical times in the infinite-time Cesaro sense; it does
not give a finite mixing time.
\end{abstract}

\maketitle

\section{Introduction}
\label{sec:introduction}

One of the old questions of statistical physics is why a system described
by reversible dynamics can nevertheless look equilibrated for most of the
time. In quantum theory this question goes back at least to von Neumann's
quantum ergodic theorem; see the modern translation and discussion in
Ref.~\cite{GoldsteinLebowitzTumulkaZanghi2010}. During the last years,
equilibration and thermalisation of closed quantum systems have become
precise subjects in their own right
\cite{Tasaki1998,Reimann2008,LindenPopescuShortWinter2009,
ShortFarrelly2012,GoldsteinLebowitzMastrodonatoTumulkaZanghi2010,
GogolinEisert2016,DAlessioKafriPolkovnikovRigol2016,
VariziJonathanDeOliveira2026}.
A small subsystem can spend most of the time close to an equilibrium
state, provided suitable spectral or effective-dimension assumptions are
satisfied. A further question is when that state is the Gibbs state fixed
by the subsystem Hamiltonian and the bath temperature.

This question is related to canonical typicality
\cite{PopescuShortWinter2006,GoldsteinLebowitzTumulkaZanghi2006,
Reimann2010}, the eigenstate thermalisation hypothesis
\cite{Deutsch1991,Srednicki1994,RigolDunjkoOlshanii2008,Rigol2009},
and relaxation in many-body systems
\cite{CramerFleschMcCullochSchollwoeckEisert2008,CramerEisert2010,
BanulsCiracHastings2011,CassidyClarkRigol2011,
GluzaKrumnowFriesdorfGogolinEisert2016}.
For quadratic Hamiltonians, the conserved mode occupations usually lead
to a generalized Gibbs ensemble
\cite{GluzaEisertFarrelly2019,MurthySrednicki2019,
LucasPiroliDeNardisDeLuca2022}.
Single-particle and quasiparticle forms of eigenstate thermalisation have
also been studied in this setting
\cite{LydzbaZhangRigolVidmar2021,LydzbaMierzejewskiRigolVidmar2023,
TokarczykVidmarLydzba2024}.
Both decay of non-Gaussian correlations and recurrences occur in
effectively free systems, so the meaning of thermalisation must be stated
carefully \cite{SchweiglerGluzaTajikEtAl2021}.

Several earlier results relate one-particle escape to relaxation of
fermionic samples. Aschbacher et al.~\cite{AschbacherJaksicPautratPillet2007}
prove convergence for states normal to a reference quasifree state,
including non-Gaussian local perturbations, under scattering assumptions
for infinite reservoirs. Hamza and Joye studied thermalisation of finite fermionic samples coupled
to infinite quasifree reservoirs \cite{HamzaJoye2017}.
Raqu\'epas treated correlated structured environments \cite{Raquepas2020},
and Andr\'eys, Joye, and Raqu\'epas studied nonequilibrium fermionic
walkers \cite{AndreysJoyeRaquepas2021}.
These discrete-time reservoir results include general even sample states.
They show how the decay of the sample part of evolved fermionic operators
removes the dependence on its initial state and gives quasifree limiting
states. Farrelly, Brand\~ao, and Cramer obtained local
return-to-equilibrium bounds for finite quantum lattices under locality,
clustering, and spectral assumptions \cite{FarrellyBrandaoCramer2017}.
More recently, Ptaszy\'nski and Esposito related thermalisation of a
fermionic impurity to single-particle delocalisation and its failure to
localisation \cite{PtaszynskiEsposito2025}.
Panduranghan-Udhayashankar, Ares, and Calabrese studied a finite free-fermion
system joined to thermal reservoirs and derived Gaussian-state relaxation
in a hydrodynamic setting
\cite{PanduranghanUdhayashankarAresCalabrese2026}.

Gaussification theorems also control non-Gaussian initial states under
clustering and delocalising-transport assumptions
\cite{GluzaKrumnowFriesdorfGogolinEisert2016,GluzaEisertFarrelly2019,
MurthySrednicki2019}. A product Gibbs bath with an arbitrary disturbance
in a region of bounded diameter satisfies the clustering assumption
uniformly over that disturbance. Gaussification compares the evolving
state with the Gaussian state having the same time-dependent covariance.
Where the lattice and transport hypotheses hold, a separate covariance
argument can identify the prescribed Gibbs target. Here we bound the
distance to that target through the subsystem return block, without a
clustering or spatial-diameter assumption on the subsystem state.

Dynamical criteria based on finite-time autocorrelations and subspace
alignment have been developed by Vikram
\cite{Vikram2026Bypassing,Vikram2026NoAverages}.
Subspace return probabilities also control thermalisation of
concentrated macroscopic observables \cite{Vikram2026Aperiodicity}.
Our normalised one-particle return weight is an instance of that
return quantity. Necessary-and-sufficient conditions for local
thermalisation have also been obtained using conserved-charge
projections \cite{SirkerKonstantinidisAndraschkoSedlmayr2014}.
The task here is to turn the one-particle return block into a quantitative
bound on the full subsystem density operator.

In this work we consider a finite bath and an autonomous quadratic
Hamiltonian which preserves the bare energy exactly. We ask for a
criterion that controls the full subsystem density operator for every
physical initial state. We use the structure of quasifree channels to
prove a pointwise trace-distance estimate whose constant does not depend
on the subsystem size or on the Gibbs occupations. The estimate controls
all subsystem correlations, including those not determined by the covariance.
An empty/full occupation test gives the converse. Together these yield
a necessary-and-sufficient return criterion for fixed subsystem size
and explicit finite-bath bounds for sparse hopping graphs. These results
give a quantitative connection between one-particle escape and the Gibbs
error on the subsystem Fock space. No simple one-particle spectrum or
nonresonant many-body gaps are required.

The construction is also related to the random-Hamiltonian approach to
equilibration \cite{MasanesRoncagliaAcin2013, VinayakZnidaric2012, BrandaoCwiklinskiHorodeckiHorodeckiKorbiczMozrzymas2012}. There
convergence to equilibrium when the Hamiltonian eigenbasis is drawn from
the Haar measure was studied. Random-graph and local random-matrix models retain more
of the connectivity of many-body systems
\cite{NickelsenKastner2020,PollockKrothPagliaroliIadecolaRiddell2025}.
Here the hopping can have bounded degree, and every edge connects modes
with the same bare energy. This resonance condition makes the reduced
channel a thermal operation at every time
\cite{JanzingWocjanZeierGeissIssel2000,HorodeckiOppenheim2013,
BrandaoHorodeckiOppenheimRenesSpekkens2013,
BrandaoHorodeckiNgOppenheimWehner2015,NgWoods2018}.
A thermal operation need not thermalise a state. The additional dynamical
condition will be small return probability of the one-particle motion.

The bath is prepared with the Gibbs occupation in every resonant shell.
Thus the result is a return-to-equilibrium statement after an arbitrary
disturbance of the subsystem. The target is the Gibbs state of the bare
Hamiltonian, which is stationary because the hopping commutes with that
Hamiltonian. It is generally different from the Gibbs state of the full
Hamiltonian including the hopping. We keep this distinction explicit
throughout.

We prove the estimate by comparing the canonical channel with a full
fermionic swap and bounding the second and fourth generator moments.
The reduction uses established fermionic Gaussian-channel structure
\cite{BravyiFLO2005,DierckxFannesPogorzelska2008,GreplovaGiedke2018}.
For a tracial bath, we derive a constant-one estimate by controlling the
even Majorana expansion supplied by Bravyi's product-channel formula
\cite{Bravyi2005}. For Gaussian inputs, applying the trace-distance
inequality of Bittel et al.~\cite{BittelMeleEisertLeone2025} to the
stationary covariance identity gives the same constant.
The time-averaged return weight is a local sum of entries of the
quantum-walk average mixing matrix \cite{Godsil2013}. Combining the
channel bound with the path and cycle formulas gives deterministic
examples. Using the delocalisation theorem of Huang and Yau
\cite{HuangYau2024} gives random regular examples at any fixed degree
at least three.
The typical-time conclusions below concern infinite-time averages.

The paper is organised as follows. Section~\ref{sec:model} introduces the
model and its thermal-operation structure. Section~\ref{sec:main-results}
states the return criterion, and Sec.~\ref{sec:majorana-reduction} proves
the arbitrary-input bound. Section~\ref{sec:return-delocalisation}
relates the criterion to spectral projectors and applies it to sparse
graphs. Section~\ref{sec:gaussian-inputs} treats Gaussian inputs and a
non-Gaussian two-mode example. We discuss equilibration and the physical
limitations in Sec.~\ref{sec:discussion}. The appendices give the
fermionic conventions and additional proofs.

\section{Model and thermal-operation structure}
\label{sec:model}

We consider a finite fermionic system with one-particle space
\(\bbC^N\) and canonical basis \(\{\ket{1},\ldots,\ket{N}\}\).
The creation and annihilation operators satisfy
\[
 \{f_j,f_k^\dagger\}=\delta_{jk}\Id,\qquad
 \{f_j,f_k\}=\{f_j^\dagger,f_k^\dagger\}=0.
\]
The modes are partitioned into disjoint energy shells
\([N]=\bigsqcup_{\alpha\in\calA_N}I_{\alpha,N}\).
All modes in shell \(\alpha\) have the same bare energy
\(\varepsilon_\alpha\). We usually omit the second index and put
\(N_\alpha=|I_\alpha|\). The shell number operator and bare Hamiltonian
are
\begin{equation}
 \widehat N_\alpha=\sum_{j\in I_\alpha}f_j^\dagger f_j,
 \qquad H_0=\sum_\alpha\varepsilon_\alpha\widehat N_\alpha.
 \label{eq:bare-hamiltonian}
\end{equation}
The shell decomposition allows several system energies, each with many
resonant bath modes.

Let \(S\subset[N]\) contain \(s\ge1\) modes, and let
\(B=[N]\setminus S\). Write
\(S_\alpha=S\cap I_\alpha\), \(B_\alpha=B\cap I_\alpha\), and
\(s_\alpha=|S_\alpha|\), so \(\sum_\alpha s_\alpha=s\).
A shell is active when \(s_\alpha>0\). All finite-size estimates below
hold for every \(s\); the necessary-and-sufficient limit criterion is
stated for fixed \(s\).
The system and bath Hamiltonians are
\begin{equation}
 H_S=\sum_\alpha\varepsilon_\alpha
       \sum_{j\in S_\alpha}f_j^\dagger f_j,
 \qquad H_B=H_0-H_S.
 \label{eq:system-bath-hamiltonians}
\end{equation}
At inverse temperature \(\beta\), define
\begin{equation}
 \gS=\frac{e^{-\beta H_S}}{\Tr e^{-\beta H_S}},
 \qquad
 \gB=\frac{e^{-\beta H_B}}{\Tr e^{-\beta H_B}}.
\end{equation}
Each mode in shell \(\alpha\) has Gibbs occupation
\begin{equation}
 q_\alpha=\frac{1}{1+e^{\beta\varepsilon_\alpha}}.
 \label{eq:q-alpha}
\end{equation}

We order all system modes before the bath modes and use the induced
factorisation
\(\calF(\bbC^S\oplus\bbC^B)
\cong\calF(\bbC^S)\otimes\calF(\bbC^B)\).
In this convention,
\begin{equation}
 f(u\oplus0)=f_S(u)\otimes\Id,
 \quad f(0\oplus v)=\parity_S\otimes f_B(v),
 \label{eq:fock-factorisation}
\end{equation}
where \(\widehat N_X=\sum_{j\in X}f_j^\dagger f_j\) for \(X=S,B\),
and \(\parity_S=(-1)^{\widehat N_S}\) is system parity.
We call a density operator physical, or even, when
\([\rho_S,\parity_S]=0\). This allows both parity sectors and
coherences within each sector; it does not require support only on states
with an even number of particles. The initial state is
\(\rho_S\otimes\gB\), with arbitrary even \(\rho_S\).
Appendix~\ref{app:fermionic-conventions} records the parity conventions.

Inside each shell, let \(h_\alpha\) be a Hermitian hopping matrix.
We set
\begin{equation}
 H_{\mathrm{int}}=\sum_\alpha\sum_{j,k\in I_\alpha}
 (h_\alpha)_{jk}f_j^\dagger f_k,
 \qquad h=\bigoplus_\alpha h_\alpha.
 \label{eq:interaction-hamiltonian}
\end{equation}
Relative to \(S_\alpha\oplus B_\alpha\),
\begin{equation}
 h_\alpha=
 \begin{pmatrix}
 h_{\alpha,SS}&h_{\alpha,SB}\\
 h_{\alpha,BS}&h_{\alpha,BB}
 \end{pmatrix}.
 \label{eq:shell-block-decomposition}
\end{equation}
Thus \(H_{\mathrm{int}}\) includes hopping inside the system and bath
as well as hopping between them. Only its off-diagonal blocks exchange
particles between \(S\) and \(B\).

The CAR give
\[
 [f_\ell^\dagger f_\ell,f_j^\dagger f_k]
 =(\delta_{\ell j}-\delta_{\ell k})f_j^\dagger f_k.
\]
For \(H_{\mathrm{diag}}=\sum_\ell\varepsilon_\ell
f_\ell^\dagger f_\ell\), it follows that
\begin{equation}
 [H_{\mathrm{diag}},f_j^\dagger f_k]
 =(\varepsilon_j-\varepsilon_k)f_j^\dagger f_k.
 \label{eq:hopping-commutator}
\end{equation}
Every nonzero hopping coefficient connects equal bare energies, and hence
\begin{equation}
 [H_{\mathrm{int}},H_0]=0.
 \label{eq:energy-preserving}
\end{equation}
This is the role of exact resonance. Degenerate energy gaps alone would
not make one-body hopping energy preserving; gap matching belongs to
different transition-exchange interactions.

The autonomous unitary and reduced dynamics are
\begin{align}
 W_t&=e^{-it(H_0+H_{\mathrm{int}})},
 \label{eq:schroedinger-unitary}\\
 \Phi_t(\rho_S)&=\Tr_B\!
 \left[W_t(\rho_S\otimes\gB)W_t^\dagger\right].
 \label{eq:thermal-channel-schroedinger}
\end{align}
Since \([W_t,H_S+H_B]=0\), the Gibbs bath and this unitary define a
thermal operation at every \(t\)
\cite{JanzingWocjanZeierGeissIssel2000,HorodeckiOppenheim2013,
BrandaoHorodeckiOppenheimRenesSpekkens2013,
BrandaoHorodeckiNgOppenheimWehner2015}.
Moreover,
\begin{equation}
 \gS\otimes\gB=\frac{e^{-\beta H_0}}{\Tr e^{-\beta H_0}}
 \quad\Longrightarrow\quad \Phi_t(\gS)=\gS.
 \label{eq:gibbs-fixed}
\end{equation}
The implication follows because \(W_t\) commutes with \(H_0\).
The Gibbs state is therefore an exact fixed point, but this alone says
nothing about approach to that state. The identity channel, for example,
is also a thermal operation.

For the proofs, put \(U_t=e^{-itH_{\mathrm{int}}}\) and define
\begin{equation}
 \widetilde\Phi_t(\rho_S)=
 \Tr_B\!\left[U_t(\rho_S\otimes\gB)U_t^\dagger\right].
 \label{eq:thermal-channel-interaction}
\end{equation}
Equation~\eqref{eq:energy-preserving} gives
\(W_t=e^{-itH_S}e^{-itH_B}U_t\). Invariance of the partial trace under
bath conjugation then yields
\begin{equation}
 \Phi_t(\rho_S)=e^{-itH_S}\widetilde\Phi_t(\rho_S)e^{itH_S}.
 \label{eq:schroedinger-interaction-relation}
\end{equation}
Since \([H_S,\gS]=0\),
\begin{equation}
 \Dt(\Phi_t(\rho_S),\gS)=
 \Dt(\widetilde\Phi_t(\rho_S),\gS),
 \label{eq:trace-distance-picture-invariance}
\end{equation}
where \(\Dt(\rho,\sigma)=\frac12\norm{\rho-\sigma}_1\).
We can therefore prove the distance estimates in the interaction picture.

The target in Eq.~\eqref{eq:gibbs-fixed} is the Gibbs state of the
\emph{bare} Hamiltonian. It is generally different from
\(e^{-\beta(H_0+H_{\mathrm{int}})}/Z\). In particular, hopping inside
the bath leaves its prepared state stationary but need not leave it
thermal with respect to the full bath Hamiltonian including that hopping.
We study return to the specified bare-Gibbs preparation after changing
the subsystem state.

\begin{remark}[Chemical potential]
\label{rem:chemical-potential}
The Fock spaces contain all particle-number sectors, so the above states
are grand-canonical Gibbs states at chemical potential zero. For a common
chemical potential \(\mu\), replace \(H_S,H_B\) in their Gibbs
weights by \(H_S-\mu\widehat N_S,H_B-\mu\widehat N_B\).
The hopping also conserves \(\widehat N_S+\widehat N_B\).
Every estimate below is unchanged after replacing the occupations by
\(q_{\alpha,\mu}=(1+e^{\beta(\varepsilon_\alpha-\mu)})^{-1}\).
The thermodynamic interpretation is then a Gibbs-preserving operation
with two commuting conserved quantities
\cite{GuryanovaPopescuShortSilvaSkrzypczyk2016}.
\end{remark}

\section{Main results}
\label{sec:main-results}

Let \(P_S\) be the one-particle projection onto the system modes,
distinct from the Fock-space parity \(\parity_S\). Define
\begin{equation}
 K_t=P_Se^{-iht}P_S
 =\bigoplus_\alpha P_{S_\alpha}e^{-ih_\alpha t}P_{S_\alpha}.
 \label{eq:return-block-definition}
\end{equation}
We regard \(K_t\) as an operator on \(\bbC^S\), and write
\(\norm{K_t}_{\HS}^2=\Tr(K_t^\dagger K_t)\).
Its \((x,y)\) entry is the amplitude for a particle initially at system
mode \(y\) to be found at system mode \(x\).

For a nonnegative scalar function, our convention is
\begin{equation}
 \av{g(t)}=\limsup_{T\to\infty}\frac1T\int_0^Tg(t)\,dt.
 \label{eq:time-average-convention}
\end{equation}
The average defining the local return weight
\begin{equation}
 R_S:=\av{\norm{K_t}_{\HS}^2}
 \label{eq:local-return-weight}
\end{equation}
is an ordinary limit. It is the sum, over initial system modes, of their
time-averaged probabilities to return anywhere in the system. In particular,
\(\norm{K_t}_{\HS}^2/s\) is the return probability of the maximally
mixed state on the system one-particle subspace. It is the subspace
return quantity of Ref.~\cite{Vikram2026Aperiodicity}, applied on the
one-particle Hilbert space. The estimate below connects it to trace
distance on the subsystem Fock space. We also put
\begin{equation}
 E_S(t)=\sup_{\rho_S:\,[\rho_S,\parity_S]=0}
 \Dt(\Phi_t(\rho_S),\gS),
 \label{eq:uniform-error}
\end{equation}
where the supremum is over density operators.

\begin{theorem}[Deterministic resonant-shell thermalisation]
\label{thm:deterministic-main}
For the model of Sec.~\ref{sec:model}, let \(r_1(t),\ldots,r_s(t)\)
be the singular values of \(K_t\), and set
\(c_*=(1+\sqrt3)\pi^2/8\). At every time,
\begin{align}
 \frac{\norm{K_t}_{\HS}^2}{2s}
 &\le E_S(t),
 \label{eq:return-lower-bound}\\
 E_S(t)
 &\le\min\left\{1,
       \left(\sum_{j=1}^s\arcsin r_j(t)\right)^2\right\}
 \label{eq:arcsin-bound}\\
 E_S(t)
 &\le\min\left\{1,\frac{1+\sqrt3}{2}
                    \sum_{j=1}^s(\arcsin r_j(t))^2\right\}
 \label{eq:moment-arcsin-bound}\\
 &\le\min\left\{1,c_*\norm{K_t}_{\HS}^2\right\}.
 \label{eq:pointwise-return-bound}
\end{align}
Consequently,
\begin{equation}
 \frac{R_S}{2s}\le\av{E_S(t)}\le\min\{1,c_*R_S\}.
 \label{eq:uniform-average-bound}
\end{equation}
For any sequence of such models with fixed \(s\), the following are
equivalent: \(R_S\to0\); \(\av{E_S(t)}\to0\); and vanishing mean
trace distance for both the empty and fully occupied system inputs.
\end{theorem}

The upper estimate is proved in Sec.~\ref{sec:majorana-reduction} by
reducing the channel to fermionic beam splitters and comparing it with a
full swap. We give the lower estimate here because it explains the
necessity of the return criterion.

For any even input, define its one-particle covariance by
\(C_{jk}=\Tr(\rho_S f_k^\dagger f_j)\), and put
\(Q=\bigoplus_\alpha q_\alpha\Id_{S_\alpha}\).
In the interaction picture,
\begin{equation}
 \widetilde C_S(t)-Q=K_t(C_S-Q)K_t^\dagger.
 \label{eq:covariance-return-identity-stated}
\end{equation}
This holds for non-Gaussian inputs as well. Indeed, product even inputs
have zero system--bath cross covariances. Their global covariance is the
stationary Gibbs covariance plus a matrix supported on the system block.
Conjugation by \(e^{-iht}\) and restriction to \(S\) give
Eq.~\eqref{eq:covariance-return-identity-stated}.
In the Schr\"odinger picture its right-hand side is conjugated by
\(e^{-itE_S^{(1)}}\), where
\(E_S^{(1)}=\bigoplus_\alpha\varepsilon_\alpha\Id_{S_\alpha}\).
Its trace is unchanged.

For the completely filled and empty inputs, the covariance differences
are respectively \(K_t(\Id-Q)K_t^\dagger\) and \(-K_tQK_t^\dagger\).
The operator \(M=\widehat N_S/s\) satisfies \(0\le M\le\Id\).
For any such effect,
\(\abs{\Tr M(\rho-\sigma)}\le\Dt(\rho,\sigma)\), as follows by
splitting the traceless Hermitian difference into its positive and
negative parts. Hence
\begin{align}
 D_{\mathrm{full}}(t)&\ge\frac1s
       \Tr[K_t(\Id-Q)K_t^\dagger],\nonumber\\
 D_{\mathrm{empty}}(t)&\ge\frac1s\Tr(K_tQK_t^\dagger).
 \label{eq:full-empty-test}
\end{align}
Their sum is at least \(\norm{K_t}_{\HS}^2/s\), which proves
Eq.~\eqref{eq:return-lower-bound}.
Both Fock-state density operators are even, also when the fully occupied
vector has odd parity. Averaging gives
\(R_S/s\le\av{D_{\mathrm{full}}}+\av{D_{\mathrm{empty}}}\).
Together with the upper bound, this proves the equivalences for fixed
\(s\). No lower bound on \(q_\alpha\) or \(1-q_\alpha\) is needed.

\begin{corollary}[Mean distances and typical times]
\label{cor:mean-and-times}
For every even subsystem input,
\begin{align}
 \av{\Dt(\Phi_t(\rho_S),\gS)}&\le\min\{1,c_*R_S\},
 \label{eq:deterministic-main-bound}\\
 \av{\Dt(\Phi_t(\rho_S),\gS)^2}&\le\min\{1,c_*R_S\}.
 \label{eq:deterministic-second-moment}
\end{align}
Moreover, for \(\epsilon>0\),
\begin{align}
 &\limsup_{T\to\infty}\frac1T
 \meas\{t\in[0,T]:E_S(t)>\epsilon\}\nonumber\\
 &\hspace{3em}\le\min\{1,c_*R_S/\epsilon\}.
 \label{eq:most-times-deterministic}
\end{align}
Thus the same set of good times works for all even inputs on the chosen
subsystem.
\end{corollary}
\begin{proof}
The first estimate follows by averaging
Eq.~\eqref{eq:pointwise-return-bound}. The second follows from
\(0\le\Dt^2\le\Dt\le1\).
The state set in Eq.~\eqref{eq:uniform-error} is compact, so \(E_S(t)\)
is continuous. Integrating
\(\mathbf1_{\{E_S>\epsilon\}}\le E_S/\epsilon\) proves the last
statement. No exchange of the supremum with a time average is used.
\end{proof}

The criterion is local to \(S\). To estimate it by global spectral
information, let
\(h_\alpha=\sum_\lambda\lambda\Pi_{\alpha,\lambda}\), with one
projector for every distinct eigenvalue. Define
\begin{align}
 \mu_\alpha&=\max_{x,y\in I_\alpha}
 \sum_\lambda\abs{\bra{x}\Pi_{\alpha,\lambda}\ket{y}}^2,
 \label{eq:mu-alpha}\\
 \eta_\alpha&=\sup\{\norm v_\infty:
       \norm v_2=1,\ h_\alpha v=\lambda v\}.
 \label{eq:eta-alpha}
\end{align}
The second supremum includes all vectors in each eigenspace. In
Sec.~\ref{sec:return-delocalisation} we prove
\begin{align}
 R_S&=\sum_\alpha\sum_{x,y\in S_\alpha}\sum_\lambda
       \abs{\bra{x}\Pi_{\alpha,\lambda}\ket{y}}^2
 \label{eq:return-projector-identity}\\
 &\le\sum_\alpha s_\alpha^2\mu_\alpha
 \le\sum_\alpha s_\alpha^2\eta_\alpha^2.
 \label{eq:return-block-bound-stated}
\end{align}
The projector formula is the usual quantum-walk average-mixing identity
\cite{Godsil2013}. Complete delocalisation is therefore sufficient, but
is not necessary for a chosen subsystem. A localised mode with no support
on that subsystem does not contribute to \(R_S\).

Theorem~\ref{thm:deterministic-main} controls the subsystem state for
every physical input. No external reference system is included. We also
make no statement that a finite system converges pointwise as
\(t\to\infty\); recurrences are compatible with the typical-time bound.

\section{Reduction to the one-particle return block}
\label{sec:majorana-reduction}

We now prove the upper estimate in
Theorem~\ref{thm:deterministic-main}. Quadratic fermionic evolution and
quasifree channels are standard
\cite{BravyiFLO2005,DierckxFannesPogorzelska2008,
Bravyi2005,GreplovaGiedke2018}.
The point needed here is a trace-distance estimate for arbitrary even
inputs, whose higher-order correlations need not be determined by a
covariance matrix.

The CAR give
\([H_{\mathrm{int}},f_j]=-\sum_k h_{jk}f_k\). Solving the resulting
linear Heisenberg equation yields
\begin{equation}
 U_t^\dagger f_jU_t=\sum_k(e^{-iht})_{jk}f_k.
 \label{eq:annihilation-linear-evolution}
\end{equation}
Let \(L_t=P_Se^{-iht}P_B\). The system output rows therefore satisfy
\begin{equation}
 f_{S,\mathrm{out}}=K_tf_S+L_tf_B,
 \qquad K_tK_t^\dagger+L_tL_t^\dagger=\Id_S.
 \label{eq:row-unitarity}
\end{equation}
The operators in this equation are global CAR operators, with the bath
parity strings of Eq.~\eqref{eq:fock-factorisation}. In particular,
\(K_t\) is a contraction.

\begin{lemma}[Effective bath modes]
\label{lem:effective-bath}
At a fixed time, up to input and output system rotations which preserve
\(\gS\), the reduced channel has the exact dilation
\begin{equation}
 a_j\longmapsto r_ja_j+\sqrt{1-r_j^2}\,b_j,
 \qquad j=1,\ldots,s,
 \label{eq:canonical-channel}
\end{equation}
where \(r_j\) are the singular values of \(K_t\), and the \(b_j\)
are canonical bath modes in the matching product Gibbs state.
\end{lemma}
\begin{proof}
Take a singular-value decomposition separately in each shell,
\(K_t=V\diag(r_1,\ldots,r_s)W^\dagger\).
The matrices \(V,W\) are block diagonal in the shells. Their second
quantisations are number-conserving system unitaries. They commute with
\(H_S\), preserve \(\gS\), and preserve parity. To construct them
explicitly, choose a Hermitian logarithm of each unitary block and
exponentiate its quadratic fermionic lift, using
Eq.~\eqref{eq:annihilation-linear-evolution}.

In these rotated input and output coordinates,
\[
 \begin{aligned}
 a_{\mathrm{out}}&=\diag(r_j)a+Tf_B,\qquad T=V^\dagger L_t,\\
 TT^\dagger&=\diag(1-r_j^2).
 \end{aligned}
\]
For \(r_j<1\), put
\(b_j=(Tf_B)_j/\sqrt{1-r_j^2}\).
The CAR and the last identity imply
\(\{b_j,b_k^\dagger\}=\delta_{jk}\Id\) and
\(\{b_j,b_k\}=0\).
Each \(b_j\) uses bath modes from the shell of \(a_j\).
Complete these orthonormal rows to a unitary basis change inside each bath
shell. That change preserves its Gibbs state, since this state is
proportional to
\(e^{-\beta\varepsilon_\alpha\widehat N_{B_\alpha}}\) and the shell
number is invariant. The selected modes are consequently in a product
Gibbs state, factorised from the unused modes.

If \(r_j=1\), the corresponding row of \(T\) vanishes. We can append
an unused Gibbs mode with the appropriate energy to supply \(b_j\) in
Eq.~\eqref{eq:canonical-channel}; its coefficient is zero. This also
handles baths with fewer than \(s\) modes.

The beam-splitter dilation in Eq.~\eqref{eq:canonical-channel} has the
same Heisenberg images of all system creation and annihilation operators
as the rotated original dilation. Products of these operators span the
system matrix algebra, so their full Heisenberg images and output
expectations agree for every input. Tracing out the unused bath modes
does not change them. This proves equality of channels, including on
non-Gaussian states.
\end{proof}

\begin{lemma}[Full fermionic swap]
\label{lem:full-swap}
Let
\begin{equation}
 J_j=a_j^\dagger b_j-b_j^\dagger a_j,
 \qquad U_{\mathrm{sw}}=
 \exp\!\left(\frac{\pi}{2}\sum_{j=1}^sJ_j\right).
 \label{eq:full-swap-unitary}
\end{equation}
If \(\rho\) is even and \(\gamma\) is the matching product Gibbs
state, then in the ordered system--bath factorisation,
\begin{equation}
 U_{\mathrm{sw}}(\rho\otimes\gamma)U_{\mathrm{sw}}^\dagger
 =\gamma\otimes\rho.
 \label{eq:full-swap-state}
\end{equation}
\end{lemma}
\begin{proof}
The generators on different pairs commute. On a single pair,
\([J_j,a_j]=-b_j\) and \([J_j,b_j]=a_j\), so
\[
 U_{\mathrm{sw}}a_j^\dagger U_{\mathrm{sw}}^\dagger=-b_j^\dagger,
 \qquad
 U_{\mathrm{sw}}b_j^\dagger U_{\mathrm{sw}}^\dagger=a_j^\dagger.
\]
The vacuum is fixed. For occupation strings \(x,y\), with particle
counts \(|x|,|y|\), reordering the transformed creation operators gives
\begin{equation}
 U_{\mathrm{sw}}\ket{x}_S\ket{y}_B
 =(-1)^{|x|(1+|y|)}\ket{y}_S\ket{x}_B.
 \label{eq:swap-occupation-sign}
\end{equation}
The factor \((-1)^{|x|}\) comes from the transformation of the system
creation operators; \((-1)^{|x||y|}\) comes from moving the two creation
blocks past one another.
Write \(\gamma=\sum_y p_y\ket y\bra y\) and
\(\rho=\sum_{x,x'}\rho_{xx'}\ket x\bra{x'}\).
Evenness implies \(\rho_{xx'}=0\) unless \(|x|\) and \(|x'|\)
have the same parity. For every nonzero term, the relative phase from
Eq.~\eqref{eq:swap-occupation-sign} is
\((-1)^{(|x|-|x'|)(1+|y|)}=1\).
The resulting density matrix is therefore \(\gamma\otimes\rho\).
\end{proof}

\begin{proof}[Proof of the upper bound in Theorem~\ref{thm:deterministic-main}]
By Eq.~\eqref{eq:trace-distance-picture-invariance} and
Lemma~\ref{lem:effective-bath}, it suffices to consider
Eq.~\eqref{eq:canonical-channel} for a rotated even input \(\rho'\).
The unitary \(e^{\phi_jJ_j}\) obeys
\[
 e^{-\phi_jJ_j}a_je^{\phi_jJ_j}
 =\cos\phi_j\,a_j+\sin\phi_j\,b_j.
\]
Choose \(\phi_j=\arccos r_j\) and
\(\theta_j=\pi/2-\phi_j=\arcsin r_j\). Since the generators commute,
the full unitary is \(e^GU_{\mathrm{sw}}\), where
\(G=-\sum_j\theta_jJ_j\).
After the full swap, Lemma~\ref{lem:full-swap} gives
\(\sigma_0=\gS\otimes\rho'_B\).
Define
\[
 \sigma_u=e^{uG}\sigma_0e^{-uG},
 \qquad \tau_u=\Tr_B\sigma_u,
 \qquad 0\le u\le1.
\]
Then \(\tau_0=\gS\), and \(\tau_1\) is the output of interest.

The bath state \(\rho'_B\) is even, including when the original input
has pairing or coherences between different shells. In the ordered
tensor factorisation, write \(b_j=\parity_S\otimes b_j^{(B)}\), where
\(b_j^{(B)}\) acts on the bath Fock space. Its expectation and that of
its adjoint vanish in \(\rho'_B\), since conjugation by bath parity
reverses their signs. Every term of \(G\) has one such odd bath factor,
with the parity string remaining on the system. Therefore
\begin{equation}
 \tau'_0=\Tr_B[G,\sigma_0]=0.
 \label{eq:zero-first-derivative}
\end{equation}
This cancellation is the reason for the squared return amplitude.

Taylor's formula with integral remainder gives
\begin{equation}
 \tau_1-\gS=\int_0^1(1-u)
 \Tr_B[G,[G,\sigma_u]]\,du.
 \label{eq:taylor-return}
\end{equation}
The double commutator is Hermitian. Partial trace contracts the trace norm
of Hermitian operators, since a system test contraction lifts to
\(O\otimes\Id_B\) with the same operator norm. Also,
\[
 \norm{[G,[G,\sigma_u]]}_1
 \le4\norm G_\op^2\norm{\sigma_u}_1
 =4\norm G_\op^2.
\]
It follows that
\begin{equation}
 \Dt(\tau_1,\gS)
 \le\frac12\int_0^1(1-u)4\norm G_\op^2\,du
 =\norm G_\op^2.
 \label{eq:generator-distance}
\end{equation}
On each pair, \(J_j\) vanishes on the empty and doubly occupied
states and has eigenvalues \(i,-i\) in the one-particle sector.
Thus \(\norm{J_j}_\op=1\), and
\(\norm G_\op\le\sum_j\theta_j\).
This proves Eq.~\eqref{eq:arcsin-bound} for every even input and hence
for their supremum.

To remove the subsystem-size factor from this estimate, put
\(H=iG=\sum_j\theta_jh_j\), where \(h_j=-iJ_j\), and write
\(S_\theta=\sum_j\theta_j^2\).
The operators \(h_j\) are Hermitian and commute. Their squares are
\[
 h_j^2=n_{a_j}(1-n_{b_j})+(1-n_{a_j})n_{b_j}=:Q_j,
 \qquad h_j^4=Q_j,
\]
where \(Q_j\) is a projection. Conjugation by the system-mode parity
\(Z_j=1-2n_{a_j}\) flips \(h_j\) and leaves every \(h_k\),
\(k\ne j\), unchanged. It also leaves \(\sigma_0\) unchanged,
because \(\gS\) is diagonal in the occupations. This conjugation is
valid in the ordered tensor representation: \(Z_j\) commutes with
\(\parity_S\), and hence with every global bath annihilator.
It follows that the expectation of \(\prod_jh_j^{m_j}\) in
\(\sigma_0\) vanishes whenever any \(m_j\) is odd. Thus
\begin{align}
 \Tr(\sigma_0H^2)
 &=\sum_j\theta_j^2\Tr(\sigma_0Q_j)\le S_\theta,
 \label{eq:second-generator-moment}\\
 \Tr(\sigma_0H^4)
 &=\sum_j\theta_j^4\Tr(\sigma_0Q_j)
   +6\sum_{i<j}\theta_i^2\theta_j^2\Tr(\sigma_0Q_iQ_j)
 \notag\\
 &\le3S_\theta^2.
 \label{eq:fourth-generator-moment}
\end{align}
Here \(Q_iQ_j\) is a projection, and
\(\sum_j\theta_j^4+6\sum_{i<j}\theta_i^2\theta_j^2
=3S_\theta^2-2\sum_j\theta_j^4\).
The same moments hold in \(\sigma_u\), since
\(e^{uG}=e^{-iuH}\) commutes with \(H\).

For any density operator \(\sigma\), Schatten Cauchy--Schwarz gives
\[
 \norm{H^2\sigma}_1
 =\norm{(H^2\sqrt\sigma)\sqrt\sigma}_1
 \le\sqrt{\Tr(\sigma H^4)}.
\]
The adjoint \(\sigma H^2\) has the same norm, while
\(H\sigma H\) is positive and has trace \(\Tr(\sigma H^2)\).
Expanding the double commutator therefore yields
\begin{align}
 \norm{[G,[G,\sigma_u]]}_1
 &=\norm{[H,[H,\sigma_u]]}_1\notag\\
 &\le2\sqrt{\Tr(\sigma_uH^4)}+2\Tr(\sigma_uH^2)\notag\\
 &\le2(1+\sqrt3)S_\theta.
 \label{eq:moment-commutator-bound}
\end{align}
Using this in Eq.~\eqref{eq:taylor-return}, including the factor
\(1/2\) in trace distance and \(\int_0^1(1-u)du=1/2\), gives
\(\Dt(\tau_1,\gS)\le(1+\sqrt3)S_\theta/2\).
This proves Eq.~\eqref{eq:moment-arcsin-bound}.

Finally, convexity on \([0,1]\) gives
\(\arcsin r\le\pi r/2\), and hence
\[
 S_\theta\le\frac{\pi^2}{4}\sum_jr_j^2
 =\frac{\pi^2}{4}\norm{K_t}_{\HS}^2.
\]
Together with \(\Dt\le1\), this proves
Eq.~\eqref{eq:pointwise-return-bound}. No inverse Gibbs occupation
occurs, so the bound also holds at zero or unit occupation.
\end{proof}

Appendix~\ref{app:majorana-proof} gives an independent Majorana expansion
which also shows that the first nonzero terms contain two return factors.
Its constant is exponential in \(s\), so the swap argument is used for
the main estimates.

\section{Return amplitudes, delocalisation, and sparse graphs}
\label{sec:return-delocalisation}

\subsection{Spectral projectors and the local criterion}

Let \(\Pi_{\alpha,\lambda}\) be the spectral projectors of
\(h_\alpha\). For \(x,y\in I_\alpha\),
\[
 \bra{x}e^{-ih_\alpha t}\ket{y}
 =\sum_\lambda e^{-it\lambda}
       \bra{x}\Pi_{\alpha,\lambda}\ket{y}.
\]
Every cross term between distinct eigenvalues vanishes on averaging,
because
\[
 \frac1T\int_0^T e^{-it(\lambda-\lambda')}dt
 =\frac{1-e^{-iT(\lambda-\lambda')}}{iT(\lambda-\lambda')}
 \longrightarrow0
 \quad(\lambda\ne\lambda').
\]
Hence
\begin{equation}
 \av{\abs{\bra{x}e^{-ih_\alpha t}\ket{y}}^2}
 =\sum_\lambda\abs{\bra{x}\Pi_{\alpha,\lambda}\ket{y}}^2.
 \label{eq:transition-bound-by-mu}
\end{equation}
Summing over \(x,y\in S_\alpha\) and over shells proves
Eq.~\eqref{eq:return-projector-identity}. This is the average-mixing
matrix of the continuous-time quantum walk \cite{Godsil2013}.
The calculation separates distinct eigenvalues, with no assumption about
their multiplicities or the degeneracies of many-body gaps.

For a spectral projector \(\Pi\), if \(\Pi\ket{x}\ne0\), then
\(v=\Pi\ket{x}/\norm{\Pi\ket{x}}_2\) is a normalised eigenvector.
Therefore
\begin{equation}
 \bra{x}\Pi\ket{x}=\abs{\braket{x|v}}^2\le\eta_\alpha^2.
 \label{eq:projector-diagonal-bound-paper}
\end{equation}
If \(\Pi\ket{x}=0\), the inequality also holds.
Cauchy--Schwarz gives
\[
 \abs{\bra{x}\Pi\ket{y}}^2
 \le\bra{x}\Pi\ket{x}\bra{y}\Pi\ket{y}.
\]
Summing over \(\lambda\) and using
\(\sum_\lambda\Pi_{\alpha,\lambda}=\Id\) yields
\(\mu_\alpha\le\eta_\alpha^2\).
Finally, the definition of \(\mu_\alpha\) bounds each of the
\(s_\alpha^2\) local matrix entries. This proves
Eq.~\eqref{eq:return-block-bound-stated}.

One can also interpret \(\mu_\alpha\) as the largest diagonal
average return probability. If \(M_{xy}\) denotes the right-hand side
of Eq.~\eqref{eq:transition-bound-by-mu}, projector Cauchy--Schwarz and
then Cauchy--Schwarz over \(\lambda\) give
\[
 M_{xy}\le
 \sum_\lambda(\Pi_\lambda)_{xx}(\Pi_\lambda)_{yy}
 \le\sqrt{M_{xx}M_{yy}}.
\]
Thus its largest entry is attained on the diagonal. The local sum
\(R_S\) keeps more information than this largest entry.

\subsection{Paths and cycles}

The average mixing matrices of paths and cycles are known explicitly
\cite[Lemmas~4.3 and 6.1]{Godsil2013}. We give the elementary estimates
needed to apply the return criterion. Let one shell carry the adjacency
matrix of the path \(P_N\). Its eigenpairs are
\begin{align}
 v_k(x)&=\sqrt{\frac{2}{N+1}}
       \sin\frac{\pi kx}{N+1},\nonumber\\
 \lambda_k&=2\cos\frac{\pi k}{N+1},
 \qquad k,x=1,\ldots,N.
 \label{eq:path-eigenpairs}
\end{align}
The eigenvalue equation follows from the sine addition formula and the
zero boundary values at \(x=0,N+1\). The eigenvalues are distinct,
and the normalisation follows by summing
\(\sin^2 z=(1-\cos2z)/2\) over the finite geometric series.
Hence \(\eta^2\le2/(N+1)\), and
\begin{equation}
 R_S\le\frac{2s^2}{N+1},
 \qquad
 \av{E_S(t)}\le
 \min\left\{1,\frac{2c_*s^2}{N+1}\right\}.
 \label{eq:path-return-bound}
\end{equation}
This is a deterministic nearest-neighbour example with degree at most two.

For the cycle \(C_N\), \(N\ge3\), the Fourier eigenvectors are
\(N^{-1/2}e^{2\pi ikx/N}\), with eigenvalues
\(2\cos(2\pi k/N)\). Equal eigenvalues come from \(k\) and
\(N-k\); the eigenspace dimensions are one or two. A projector of
dimension \(d_\lambda\) has diagonal entries \(d_\lambda/N\).
For any unit vector in that eigenspace,
\[
 |v(x)|^2=|\bra{x}\Pi_\lambda v\rangle|^2
 \le(\Pi_\lambda)_{xx}\le\frac2N.
\]
This checks delocalisation for every vector in a degenerate eigenspace,
rather than only for the Fourier basis.
The exact largest average-mixing entry is
\begin{equation}
 \mu(C_N)=
 \begin{cases}
 (2N-1)/N^2,&N\text{ odd},\\
 (2N-2)/N^2,&N\text{ even}.
 \end{cases}
 \label{eq:cycle-mu}
\end{equation}
Indeed, every entry is bounded by
\(N^{-2}\sum_\lambda d_\lambda^2\), with equality on the diagonal.
For odd \(N\) there is one simple eigenvalue and \((N-1)/2\)
two-dimensional eigenspaces; for even \(N\) there are two simple
eigenvalues and \((N-2)/2\) two-dimensional eigenspaces. This also
recovers the cycle average-mixing formula of Ref.~\cite{Godsil2013}.
Consequently \(R_S\le s^2\mu(C_N)<2s^2/N\).
Different resonant shells may each carry a path or cycle.

\subsection{Random regular graph shells}
\label{sec:random-regular-shells}

In every active shell, take a uniformly random simple
\(d_\alpha\)-regular graph \(G_\alpha\), with fixed
\(d_\alpha\ge3\) and admissible size \(N_\alpha\), meaning
\(N_\alpha d_\alpha\) is even and \(N_\alpha\ge d_\alpha+1\), and set
\begin{equation}
 h_\alpha=\frac{A_{G_\alpha}}{\sqrt{d_\alpha-1}}.
 \label{eq:random-regular-h-alpha}
\end{equation}
This is the usual bulk spectral normalisation. The constant eigenvector
still has eigenvalue \(d_\alpha/\sqrt{d_\alpha-1}\).
Multiplying a shell Hamiltonian by any nonzero scalar changes its time
scale but leaves its eigenspaces and infinite-time mixing matrix unchanged.

We use the following consequence of the complete delocalisation theorem
of Huang and Yau \cite{HuangYau2024}. For each fixed \(d\ge3\), there
are constants \(C_d,\kappa_d>0\) such that for sufficiently large
admissible \(N\),
\begin{equation}
 \bbP\!\left(
 \etaeig(A_G/\sqrt{d-1})\le
 \frac{(\log N)^{C_d}}{\sqrt N}\right)
 \ge1-O(N^{-\kappa_d}).
 \label{eq:HY-delocalisation}
\end{equation}
Here \(\etaeig\) has the all-eigenvectors meaning of
Eq.~\eqref{eq:eta-alpha}. Put
\(L_{N_\alpha}=(\log N_\alpha)^{C_{d_\alpha}}\).

\begin{corollary}[Random-regular resonant-shell thermalisation]
\label{cor:random-regular-main}
With probability at least
\begin{equation}
 1-\sum_{\alpha:s_\alpha>0}O(N_\alpha^{-\kappa_{d_\alpha}}),
 \label{eq:union-bound-shells}
\end{equation}
the following estimates hold for every subsystem with the specified
profile and every even input:
\begin{align}
 R_S&\le\sum_\alpha s_\alpha^2
          \frac{L_{N_\alpha}^2}{N_\alpha},
 \label{eq:random-return-weight}\\
 \av{E_S(t)}&\le\min\left\{1,
 c_*\sum_\alpha s_\alpha^2
          \frac{L_{N_\alpha}^2}{N_\alpha}\right\}.
 \label{eq:random-regular-main-bound}
\end{align}
For finitely many active shells of fixed degrees, this probability tends
to one when \(\min_{\alpha:s_\alpha>0}N_\alpha\to\infty\).
For fixed subsystem size, the mean distance then tends to zero.
\end{corollary}
\begin{proof}
Apply Eq.~\eqref{eq:HY-delocalisation} in each active shell. The union
bound gives Eq.~\eqref{eq:union-bound-shells}; independence is not needed.
On the resulting event, substitute the delocalisation bounds into
Eq.~\eqref{eq:return-block-bound-stated} and then into
Eq.~\eqref{eq:uniform-average-bound}.
The event controls all vertices and eigenvectors, so the same event works
for all subsystem locations with the specified profile.
\end{proof}

In a single shell,
\begin{equation}
 \av{E_S(t)}\le
 \min\left\{1,c_*\frac{s^2L_N^2}{N}\right\}.
 \label{eq:single-shell-main-bound}
\end{equation}
The finite-dimensional estimate therefore also permits a growing
subsystem whenever
\begin{equation}
 \frac{s^2L_N^2}{N}\longrightarrow0,
 \qquad\text{equivalently}\qquad
 s=o\!\left(\frac{\sqrt N}{L_N}\right).
 \label{eq:growing-arbitrary}
\end{equation}
Gaussian inputs and tracial baths allow the smaller constant one,
as shown next; the sufficient growing-size condition is the same.
These bounds are uniform over each chosen subsystem and its inputs. They
do not assert a bound on a time-dependent choice of subsystem after taking
the supremum over all locations inside the time average. The equivalence
in Theorem~\ref{thm:deterministic-main} remains a fixed-\(s\) statement.

\section{Gaussian inputs and non-Gaussian correlations}
\label{sec:gaussian-inputs}

\subsection{Gaussian refinement}

For an even Gaussian input, including one with pairing, we apply the
covariance-to-trace-distance inequality of Bittel et al. to the stationary
covariance identity. This gives the smaller constant one. Let the Majoranas be
\(\gamma_{2j-1}=f_j+f_j^\dagger\) and
\(\gamma_{2j}=i(f_j-f_j^\dagger)\), and define
\begin{equation}
 \Gamma_{ab}(\rho)=-\frac{i}{2}\Tr\bigl(\rho[\gamma_a,\gamma_b]\bigr).
 \label{eq:majorana-correlation-definition}
\end{equation}
We use the following trace-distance inequality for Gaussian states
\cite{BittelMeleEisertLeone2025}:
\begin{equation}
 \Dt(\rho,\sigma)\le\frac14
 \norm{\Gamma(\rho)-\Gamma(\sigma)}_1.
 \label{eq:gaussian-trace-theorem}
\end{equation}
The normalisation includes the factor \(1/2\) in the definition of
trace distance. This external result applies to mixed as well as pure
Gaussian states.

\begin{proposition}[Gaussian return bound]
\label{prop:gaussian-refinement}
For every even Gaussian input,
\begin{equation}
 \Dt(\Phi_t(\rho_S),\gS)
 \le\min\{1,\norm{K_t}_{\HS}^2\}.
 \label{eq:gaussian-D-by-K-HS}
\end{equation}
Both its mean trace distance and mean squared trace distance are at most
\(\min\{1,R_S\}\). In particular,
\begin{equation}
 \av{\Dt},\ \av{\Dt^2}
 \le\min\left\{1,\sum_\alpha s_\alpha^2\mu_\alpha\right\}
 \le\min\left\{1,\sum_\alpha s_\alpha^2\eta_\alpha^2\right\}.
 \label{eq:gaussian-deterministic-bound}
\end{equation}
\end{proposition}
\begin{proof}
Work in the interaction picture, and let \(A_t\) be the real
system--system block of the Majorana evolution. It is the realification
of \(K_t\), up to the fixed Majorana ordering and signs.
The initial global covariance is block diagonal because both factors
are even. The product Gibbs covariance is stationary. Subtracting its
evolution therefore gives
\begin{equation}
 \widetilde\Gamma_S(t)-\Gamma_\gamma
 =A_t\bigl(\Gamma_S(0)-\Gamma_\gamma\bigr)A_t^{\mathsf T}.
 \label{eq:majorana-covariance-return}
\end{equation}
For every physical state, \(\norm\Gamma_\op\le1\). Indeed, the
matrix \(\Tr(\rho\gamma_a\gamma_b)=\Id+i\Gamma\) is positive
semidefinite; its complex conjugate \(\Id-i\Gamma\) is also
positive semidefinite. Thus all eigenvalues of the Hermitian matrix
\(i\Gamma\) lie in \([-1,1]\).
It follows that \(\norm{\Gamma_S(0)-\Gamma_\gamma}_\op\le2\).
The Schatten norm inequality
\(\norm{AXB}_1\le\norm A_{\HS}\norm X_\op\norm B_{\HS}\)
now gives
\[
 \norm{\widetilde\Gamma_S(t)-\Gamma_\gamma}_1
 \le2\norm{A_t}_{\HS}^2
 =4\norm{K_t}_{\HS}^2.
\]
The output remains Gaussian under the quadratic unitary and partial
trace. Equation~\eqref{eq:gaussian-trace-theorem} proves the pointwise
estimate. Averaging \(\Dt^2\le\Dt\le1\) proves the remaining claims.
\end{proof}

For gauge-invariant Gaussian states, the covariance identity can instead be
written as Eq.~\eqref{eq:covariance-return-identity-stated}.
Appendix~\ref{app:gaussian-refinement} verifies the conversion
\(\norm{\Delta\Gamma}_1=4\norm{\Delta C}_1\), which gives
\(\Dt(\rho_C,\rho_D)\le\norm{C-D}_1\).
The Majorana proof above shows why gauge invariance is unnecessary.

For the random-regular event of
Corollary~\ref{cor:random-regular-main},
\begin{equation}
 \av{\Dt},\ \av{\Dt^2}
 \le\min\left\{1,\sum_\alpha s_\alpha^2
                        \frac{L_{N_\alpha}^2}{N_\alpha}\right\}.
 \label{eq:gaussian-random-bound}
\end{equation}
In one shell, Gaussian thermalisation therefore follows when
\(s=o(\sqrt N/L_N)\). The exceptional-time density is at most
\(\min\{1,R_S/\epsilon\}\), by the same first-moment argument as in
Corollary~\ref{cor:mean-and-times}.

\subsection{Tracial bath and arbitrary even inputs}
\label{sec:tracial-bound}

At \(\beta=0\), we derive the same constant one for arbitrary even
inputs. We start from Bravyi's action of fermionic product channels on
Majorana monomials \cite[Eq.~(4)]{Bravyi2005}. Evenness removes the odd
degrees, and a bound on the sum of the remaining coefficients gives an
estimate independent of the number of modes.

\begin{corollary}[Tracial return bound]
\label{cor:tracial-return}
For a tracial bath and every even input,
\begin{equation}
 \Dt(\Phi_t(\rho_S),\Id/2^s)
 \le\min\{1,\norm{K_t}_{\HS}^2\}.
 \label{eq:tracial-return-bound}
\end{equation}
Thus the Gaussian bounds on mean error and exceptional-time density
also apply to arbitrary even inputs at \(\beta=0\).
\end{corollary}
\begin{proof}
Use the diagonal channel of Sec.~\ref{sec:majorana-reduction} and
put \(b=(r_1,r_1,\ldots,r_s,r_s)\),
\(d=2^s\), and \(R=\sum_jr_j^2\).
The Hermitian Majorana monomials \(\Gamma_A\) from
Appendix~\ref{app:fermionic-conventions} form an orthogonal basis
with \(\Tr(\Gamma_A\Gamma_B)=d\delta_{AB}\). Write
\(\rho'=d^{-1}\sum_Aa_A\Gamma_A\), where
\(a_A=\Tr(\rho'\Gamma_A)\), \(|a_A|\le1\), and \(a_A=0\) for
odd \(|A|\). The product-channel formula multiplies each coefficient
by \(\prod_{a\in A}b_a\). Schatten Cauchy--Schwarz and
orthogonality therefore give
\begin{align}
 4\Dt^2
 &\le d\norm{\Phi(\rho')-\Id/d}_{\HS}^2\notag\\
 &\le\sum_{\substack{A\ne\varnothing\\|A|\ {\rm even}}}
             \prod_{a\in A}b_a^2\notag\\
 &\le\cosh(2R)-1=2\sinh^2R.
 \label{eq:tracial-majorana-sum}
\end{align}
For the last inequality, each sum over subsets of size \(m\) is
at most \((\sum_ab_a^2)^m/m!\), as follows by expanding the power
and retaining the terms with distinct indices; here
\(\sum_ab_a^2=2R\).
For \(0\le R\le1\), convexity gives
\(\sinh R\le R\sinh1<\sqrt2R\), so \(\Dt\le R\).
For \(R\ge1\), use \(\Dt\le1\).
The input and output rotations preserve the tracial target, completing
the proof for the original channel.
\end{proof}

\subsection{A two-mode example invisible to the covariance}
\label{sec:two-mode-example}

The arbitrary-input theorem controls more than the approach of occupation
numbers and two-point functions to their Gibbs values. Take two system
modes at \(\beta=0\), with initial state
\begin{equation}
 \rho_{\mathrm c}=
 \frac12\bigl(\ket{00}\bra{00}+\ket{11}\bra{11}\bigr)
 =\frac{\Id+\parity_S}{4}.
 \label{eq:two-mode-input}
\end{equation}
Its one-particle covariance is already \(\Id_2/2\), equal to that of
\(\gS=\Id/4\), and its anomalous two-point correlations vanish.
Nevertheless, the state is non-Gaussian and
\(\Dt(\rho_{\mathrm c},\gS)=1/2\).
For example, \(\langle n_1n_2\rangle=1/2\), whereas Wick's rule for
the Gaussian state with this covariance gives \(1/4\).

With the tracial bath \(\gB=\Id_B/2^{|B|}\), the canonical channel
reduction and Bravyi's Majorana-monomial formula \cite{Bravyi2005}
give the exact output
\begin{equation}
 \Phi_t(\rho_{\mathrm c})
 =\frac{\Id+|\det K_t|^2\parity_S}{4}.
 \label{eq:two-mode-output}
\end{equation}
Consequently,
\begin{align}
 \Dt(\Phi_t(\rho_{\mathrm c}),\gS)&=\frac12|\det K_t|^2,
 \label{eq:two-mode-distance}\\
 \langle n_1n_2\rangle_t
 -\langle n_1\rangle_t\langle n_2\rangle_t
 &=\frac14|\det K_t|^2.
 \label{eq:two-mode-connected}
\end{align}
All two-point functions remain exactly thermal. The changing information
is the fourth-order correlation. The determinant factor follows from the
four Majorana attenuation factors,
\(r_1^2r_2^2=|\det K_t|^2\).
We include it as an illustration of information missed by the covariance.
Appendix~\ref{app:two-mode-example}
proves Eq.~\eqref{eq:two-mode-output} for arbitrary complex return
blocks, including the fermionic signs. The formula holds in both
pictures because \(H_S\) commutes with parity.
This particular exact expression uses \(\beta=0\); the general
thermalisation theorem does not.

\section{Equilibration and discussion}
\label{sec:discussion}

\subsection{Gibbs thermalisation and the temporal average}
\label{sec:gibbs-equilibration}

Let \(\rho_S(t)=\Phi_t(\rho_S)\). Its temporal average
\begin{equation}
 \omega_S=\lim_{T\to\infty}\frac1T\int_0^T\rho_S(t)\,dt
 \label{eq:omega-definition}
\end{equation}
exists: finite-dimensional unitary evolution is a finite sum of
oscillatory terms, and time averaging retains only equal global energies.
Convexity and continuity of trace distance give
\begin{equation}
 \Dt(\omega_S,\gS)
 \le\av{\Dt(\rho_S(t),\gS)}\le\min\{1,c_*R_S\}.
 \label{eq:omega-close-to-gibbs}
\end{equation}
The triangle inequality then yields
\begin{equation}
 \av{\Dt(\rho_S(t),\omega_S)}\le\min\{1,2c_*R_S\}.
 \label{eq:equilibration-to-omega}
\end{equation}
The same upper bound holds for the mean squared distance, since trace
distance is at most one. For Gaussian inputs, or arbitrary even inputs
with a tracial bath, replace \(c_*\) by one.
Thus the return criterion also implies ordinary equilibration to the
temporal average.

\subsection{Physical meaning and relation to earlier results}

The bath occupations fix the Gibbs target, while the return block controls
the information retained about the subsystem input. The trace-distance
estimate and empty/full-input test give the fixed-size criterion.
Eigenvector delocalisation is one way to bound the return weight; the
criterion itself depends only on the chosen subsystem.

One-particle escape gives relaxation in quasifree
scattering theory \cite{AschbacherJaksicPautratPillet2007} and
fermionic-walker models
\cite{HamzaJoye2017,Raquepas2020,AndreysJoyeRaquepas2021}.
These use infinite reservoirs; the walker dynamics is discrete in time.
Each finite model has a discrete spectrum and recurrences, so the
infinite-reservoir convergence statement does not supply our bound.
The finite-lattice theorem of Ref.~\cite{FarrellyBrandaoCramer2017}
uses locality, clustering and spectral hypotheses, and targets the
Gibbs state of the full Hamiltonian. Here resonance and the quadratic
structure give an explicit finite-bath bound without a many-body gap
condition.

The scattering results include non-Gaussian local perturbations. For a
fixed sample and common bath preparation, convergence on a matrix-algebra
basis gives uniformity over inputs, but the constants can depend on sample
size. Our bound is uniform in both size and Gibbs occupations, allowing
estimates for growing subsystems.

Gaussification controls the non-Gaussian correlations under clustering
and transport hypotheses \cite{GluzaKrumnowFriesdorfGogolinEisert2016}.
Identifying the Gibbs limit also requires covariance convergence.
Here the product bath preparation and channel estimate control the full
Gibbs error without a spatial clustering assumption on the subsystem state.

The normalised return functional is the same subspace return probability
used by Vikram \cite{Vikram2026Aperiodicity}. His macroscopic
result uses concentration in large equilibrium subspaces;
Refs.~\cite{Vikram2026Bypassing,Vikram2026NoAverages} give microscopic
criteria using correlations and subspace alignment. Here the return
probability is evaluated on the one-particle space. Relating it to trace
distance on the subsystem Fock space requires the additional channel
estimate, which controls arbitrary even inputs for the specified Gibbs
bath preparation.

The canonical channel is a fermionic attenuator
\cite{Bravyi2005,BravyiFLO2005,DierckxFannesPogorzelska2008}.
At each fixed time its diagonal form can be represented by thermal
fermionic Ornstein--Uhlenbeck modes, including limits at zero attenuation.
Applying their spectral estimates \cite{CarlenMaas2017,BertiniDeSolePosta2024}
requires identifying the action on the full operator algebra and
controlling the even thermal eigenoperator expansion uniformly in the
number of modes. This does not make the finite-bath trajectory a
semigroup. Our swap argument avoids thermal normalisation factors and
stays uniform as occupations approach zero or one. Its constant is not
claimed to be optimal.

The comparison with free-fermion impurity and chain models also requires
some care \cite{PtaszynskiEsposito2025,
PanduranghanUdhayashankarAresCalabrese2026}.
For one physical fermionic mode, trace distance to Gibbs equals the
occupation error, and for fixed dimension trace and Frobenius norms
are equivalent. The quantitative multimode estimate, its converse and
the energy-preserving sparse construction are the relevant comparison.
The two-mode example illustrates what covariance relaxation alone misses.

The thermal-operation language specifies the conservation law and the
bath preparation. It does not supply the dynamical estimate. Earlier work
on thermal operations addresses allowed state transformations,
thermomajorisation, coherence constraints, and restricted protocols
\cite{HorodeckiOppenheim2013,BrandaoHorodeckiNgOppenheimWehner2015,
LostaglioJenningsRudolph2015,LostaglioAlhambraPerry2018,
LostaglioKorzekwa2022,KorzekwaLostaglio2022}.
The role of resonant bath spectra has also been studied systematically
\cite{vomEnde2022}. Our question is whether a sparse fixed Hamiltonian
can realise a family of thermal operations which actually returns a
disturbed subsystem to its Gibbs state.

The construction does not remove the conserved quantities of a quadratic
model. Every normal-mode occupation of the full Hamiltonian is conserved,
as are the shell particle numbers. The bath is prepared with occupation
\(q_\alpha\) in each shell, and the subsystem changes only finitely
many degrees of freedom when \(s\) is fixed. Delocalisation makes this
disturbance locally small. This explains the ordinary bare-Gibbs target
without requiring a generic initial global state to forget its mode
occupations.

The distinction between bare and full Gibbs states remains even though
the dynamics is autonomous. If
\(h_0=\bigoplus_\alpha\varepsilon_\alpha\Id_{I_\alpha}\), the
thermal one-particle covariance for the full Hamiltonian would be
\(\left[\Id+e^{\beta(h_0+h)}\right]^{-1}\).
This is generally different from the shell-constant covariance used
here. For instance, a shell with zero bare energy has occupation \(1/2\)
for every \(\beta\), while its hopping Hamiltonian can be nonzero.
Our conclusion is return to the specified stationary preparation.

This restricted preparation also explains why the result does not
conflict with necessity theorems for the eigenstate thermalisation
hypothesis. De Palma et al.~\cite{DePalmaSerafiniGiovannettiCramer2015}
require thermalisation for every bath state in appropriate energy
subspaces. Here the bath is fixed to its Gibbs state, and only the
subsystem input is arbitrary.

Purkayastha et al.~\cite{PurkayasthaGuarnieriAndersMerkli2025}
compare open- and isolated-system thermalisation and the order of
bath-size and time limits in a fermionic double-dot model. Their isolated
criterion requires exponentially small temporal fluctuations and targets
the marginal global Gibbs state. Our generally polynomial mean-distance
bound concerns the stationary bare-Gibbs preparation, so the two free-model
conclusions use different definitions and targets.

The locality assumption is fermionic locality. A bounded-degree hopping
graph gives a sparse quadratic fermionic Hamiltonian, but a
Jordan--Wigner transformation on a general graph need not give a
geometrically local qubit Hamiltonian. Random regular graphs provide a
sparse ensemble without translation symmetry. The path and cycle examples
show separately that clean Euclidean local realisations are already
covered by the deterministic theorem.

\subsection{Limits and further questions}

All statements about typical times take the infinite-time average for
each finite model before the bath-size limit. They allow recurrences and
give no finite mixing time. Indeed, replacing \(h\) by \(\delta h\),
with \(\delta>0\), leaves \(R_S\) unchanged but rescales physical
time by \(\delta^{-1}\). A finite-time estimate needs information
beyond eigenvector delocalisation, such as control of local spectral
measures or eigenvalue differences. This distinguishes the present
result from bounds aimed at equilibration time scales
\cite{GarciaPintosLindenMalabarbaShortWinter2017,
deOliveiraCharalambousJonathanLewensteinRiera2018}
and from thermalisation algorithms based on Lindbladian or repeated
system--bath dynamics
\cite{ChenBrandao2021,SlezakScandiAlhambraFrancaRouze2026}.

Small detunings between modes in the same shell would break exact
bare-energy conservation. A finite-time stability result with an explicit
detuning error would be useful, but does not follow from our
infinite-time bound. Gap-resonant transition-exchange interactions are
another extension; they need not be quadratic, so the present return-block
proof would have to be replaced. For spatial models, the open questions
concern disorder, interactions, and relaxation times rather than the
existence of clean chain examples.

The constants in the arbitrary-input estimate are not asserted to be
optimal. The two singular-value bounds in
Eqs.~\eqref{eq:arcsin-bound} and \eqref{eq:moment-arcsin-bound} can
improve on the Hilbert--Schmidt consequence. The Gaussian and tracial
estimates improve the constant. The moment, Gaussian and tracial bounds
give the same sufficient growing-subsystem condition used here.
The local criterion also suggests studying baths with
some localised modes: their effect is determined by their overlap with
the chosen subsystem, not by localisation elsewhere in the graph.

\subsection{Reproducibility and assisted preparation}

The results are analytic. The assumptions, external theorem inputs, and
proofs are stated in the article and appendices. ChatGPT (OpenAI) assisted with proof-checking derivations, preparing
numerical and consistency scripts, and editing the manuscript. Its use was guided by author-specified prompts concerning the mathematical assumptions, arguments, and statements under consideration. The author is responsible for independently examining, verifying, and revising all AI-assisted material and assume full responsibility for the accuracy and scientific content of the final work.

\section*{Acknowledgements}
This work is supported by the IRAP/MAB programme, project no. FENG.02.01IP.05-0006/23, financed by the MAB FENG program 2021-2027, Priority FENG.02, Measure FENG.02.01., with the support of the FNP (Foundation for Polish Science).

\section*{Data availability}
No experimental data were used. The derivations are contained in this
article and its appendices.

\appendix

\section{Fermionic conventions, parity, and Majorana monomials}
\label{app:fermionic-conventions}

This appendix records the fermionic conventions used in
Sec.~\ref{sec:majorana-reduction}.  The purpose is to make explicit where
the parity-even hypothesis enters the arbitrary-input theorem.

Let \(S\) contain \(s\) fermionic modes.  The annihilation and creation
operators obey
\begin{equation}
  \{f_j,f_k^\dagger\}=\delta_{jk}\Id,\qquad
  \{f_j,f_k\}=0,\qquad
  \{f_j^\dagger,f_k^\dagger\}=0 .
  \label{eq:app-CAR}
\end{equation}
After fixing an ordering of the modes, define system Majorana operators by
\begin{equation}
  \gamma_{2r-1}=f_r+f_r^\dagger,\qquad
  \gamma_{2r}=i(f_r-f_r^\dagger),
  \qquad r=1,\ldots,s .
  \label{eq:app-majoranas}
\end{equation}
They satisfy
\begin{equation}
  \gamma_a^\dagger=\gamma_a,\qquad
  \{\gamma_a,\gamma_b\}=2\delta_{ab}\Id .
  \label{eq:app-majorana-CAR}
\end{equation}

For \(A=\{a_1<\cdots<a_m\}\subseteq\{1,\ldots,2s\}\), define
\begin{equation}
  \Gamma_A
  =
  i^{m(m-1)/2}\gamma_{a_1}\cdots\gamma_{a_m},
  \qquad
  \Gamma_{\varnothing}=\Id .
  \label{eq:app-Gamma-A}
\end{equation}
The phase in Eq.~\eqref{eq:app-Gamma-A} is chosen so that
\(\Gamma_A^\dagger=\Gamma_A\).  We now verify the basic properties used in
the main text.

First, \(\Gamma_A\) is unitary.  Indeed, the square of the unphased product
\(\gamma_{a_1}\cdots\gamma_{a_m}\) is
\((-1)^{m(m-1)/2}\Id,\)
because each pair of distinct Majoranas anticommutes when the product is
reordered.  The square of the prefactor \(i^{m(m-1)/2}\) is the inverse of
this sign.  Hence \(\Gamma_A^2=\Id\).

Second, the family \(\{\Gamma_A\}_A\) is orthogonal in Hilbert--Schmidt
inner product:
\begin{equation}
  \Tr(\Gamma_A\Gamma_B)=2^s\delta_{AB}.
  \label{eq:app-Gamma-orthogonality}
\end{equation}
To prove this, note that if \(A\ne B\), then \(\Gamma_A\Gamma_B\) is, up to
a phase, a nontrivial Majorana monomial supported on the symmetric
difference \(A\triangle B\).  Such a monomial has zero trace.  If the monomial has even positive degree, choose a Majorana occurring
in it; if it has odd degree, choose a Majorana outside it. In the
latter case such a Majorana exists because there are \(2s\) in total.
The chosen \(\gamma_c\) anticommutes with the monomial, and hence
\(\Tr(M)=\Tr(\gamma_c M\gamma_c)=-\Tr(M),\)
so \(\Tr(M)=0\).  If \(A=B\), then \(\Gamma_A\Gamma_A=\Id\), whose trace on
the \(2^s\)-dimensional Fock space is \(2^s\).  This proves
Eq.~\eqref{eq:app-Gamma-orthogonality}.

The subsystem parity operator \(\parity_S\) satisfies
\(\parity_S\gamma_a\parity_S=-\gamma_a.\)
Therefore
\begin{equation}
  \parity_S\Gamma_A\parity_S=(-1)^{|A|}\Gamma_A.
  \label{eq:app-Gamma-parity}
\end{equation}
Thus even system observables are precisely linear combinations of monomials
with even \(|A|\).

We also need a coefficient estimate.  Let \(O\) be an operator with
\(\norm O_\infty\le1\), and write
\(O=\sum_A c_A\Gamma_A.\)
By Eq.~\eqref{eq:app-Gamma-orthogonality},
\(c_A=2^{-s}\Tr(\Gamma_AO).\)
Since \(\Gamma_A\) is unitary, \(\norm{\Gamma_A}_1=2^s\).  Hence by
Hölder's inequality for Schatten norms,
\begin{equation}
  |c_A|
  \le
  2^{-s}\norm{\Gamma_A}_1\norm O_\infty
  \le1.
  \label{eq:app-coefficient-bound}
\end{equation}

Finally, for an even self-adjoint operator \(X\), the trace norm may be
tested using even observables only:
\begin{equation}
  \frac12\norm X_1
  =
  \frac12
  \sup_{\substack{\norm O_\infty\le1\\O\ {\rm even}}}
  |\Tr(OX)|.
  \label{eq:app-even-duality}
\end{equation}
The usual trace-norm duality gives the same formula without the word
``even''.  Given an arbitrary test operator \(O\), define
\(O_{\rm ev}=\frac12(O+\parity_SO\parity_S).\)
Then \(O_{\rm ev}\) is even and
\(\norm{O_{\rm ev}}_\infty\le\norm O_\infty .\)
If \(X\) is even, then \(\parity_SX\parity_S=X\), and cyclicity of the trace gives
\(\Tr(O_{\rm ev}X) = \frac12\Tr(OX)+\frac12\Tr(\parity_SO\parity_SX) = \Tr(OX).\)
Thus every test observable can be replaced by an even test observable
without changing the pairing and without increasing its norm.  This proves
Eq.~\eqref{eq:app-even-duality}.

\begin{lemma}[Even bath monomials under the Fock factorisation]
\label{lem:even-bath-factorisation}
Let
\(\mathfrak h=\mathfrak h_S\oplus\mathfrak h_B\)
be the one-particle decomposition, and fix the ordered Fock-space
factorisation
\[
  \calF(\mathfrak h)
  \cong
  \calF(\mathfrak h_S)\otimes\calF(\mathfrak h_B)
\]
in which all system modes precede all bath modes.  Under this
identification,
\begin{align}
  f(u\oplus0)
  &=
  f_S(u)\otimes\Id_B,
  \label{eq:app-fock-factor-system}\\
  f(0\oplus v)
  &=
  \parity_S\otimes f_B(v),
  \label{eq:app-fock-factor-bath}
\end{align}
where \(\parity_S=(-1)^{\widehat N_S}\).  Consequently, every product of an
even number of bath Majorana operators has the form
\(\Id_S\otimes Y_B\).
\end{lemma}

\begin{proof}
Equations~\eqref{eq:app-fock-factor-system} and
\eqref{eq:app-fock-factor-bath} follow directly from the ordered
Jordan--Wigner representation.  In particular, every bath Majorana has
the form \(\parity_S\otimes\xi_b\), where \(\xi_b\) is a bath Majorana.
Therefore
\[
  (\parity_S\otimes\xi_{b_1})\cdots(\parity_S\otimes\xi_{b_m})
  =
  \parity_S^m\otimes\xi_{b_1}\cdots\xi_{b_m}.
\]
If \(m\) is even, then \(\parity_S^m=\Id_S\).
\end{proof}

\section{An independent Majorana return estimate}
\label{app:majorana-proof}

We give a second proof of the quadratic dependence on the return
amplitude. It does not use the effective-bath reduction, although its
subsystem-size constant is weaker.
Equation~\eqref{eq:annihilation-linear-evolution} gives
\[
 U_t^\dagger\gamma_aU_t=A_a+B_a,
\]
where \(A_a\) is a real system Majorana combination and \(B_a\) is a
real bath Majorana combination. The system coefficient matrix is the
realification of \(K_t\), up to the fixed ordering and sign convention.
For \(L=\sum_j x_j\gamma_j\), with real coefficients, the CAR imply
\[
 L^2=\left(\sum_jx_j^2\right)\Id,
 \qquad \norm L_\op=\norm x_2.
\]
Writing \(r=\norm{K_t}_\op\le1\), we consequently have
\[
 \norm{A_a}_\op\le r,
 \qquad \norm{A_a}_\op,\norm{B_a}_\op\le1.
\]

Let \(\Delta=\rho_S-\gS\), so \(\Tr\Delta=0\) and
\(\norm\Delta_1\le2\). Expand the evolution of an even monomial
of degree \(m\) into ordered products of the \(A_a\)'s and \(B_a\)'s.
The all-bath term has the form \(\Id_S\otimes Y_B\), by
Lemma~\ref{lem:even-bath-factorisation}; its pairing with
\(\Delta\otimes\gB\) vanishes. If a term has an odd number of system
factors, it also has an odd number of bath factors. Its bath part is odd
after tensor ordering, so its Gibbs expectation vanishes. Each remaining
term contains at least two system factors, and its norm is at most
\(r^2\). No commutativity between factors is required for this norm
estimate.

There are at most \(2^m\) terms, so the expectation difference of a
single monomial is bounded by \(2^{m+1}r^2\).
An even test observable with norm at most one has at most \(2^{2s}\)
Majorana coefficients, each of modulus at most one by
Eq.~\eqref{eq:app-coefficient-bound}. Since \(m\le2s\), trace-norm
duality gives
\begin{equation}
 \Dt(\Phi_t(\rho_S),\gS)
 \le2^{4s}\norm{K_t}_\op^2.
 \label{eq:majorana-return-bound-stated}
\end{equation}
The input and output differences are even: the global quadratic unitary
commutes with total parity, and partial trace preserves evenness.
Thus the restriction to even test observables used here is justified by
Eq.~\eqref{eq:app-even-duality}.
This argument independently verifies the cancellation of all terms
linear in a system-return amplitude. The swap proof in the main text
avoids the exponential sum over monomials.

\section{Majorana and one-particle covariance conventions}
\label{app:gaussian-refinement}

For a gauge-invariant state, define
\begin{equation}
 C_{jk}=\Tr(\rho f_k^\dagger f_j),
 \qquad 0\le C\le\Id.
 \label{eq:gauge-covariance-definition}
\end{equation}
The inequalities follow by applying positivity to linear combinations
of annihilation operators and using the CAR. Gauge invariance makes
anomalous two-point expectations vanish.

\begin{lemma}[Covariance trace-norm conversion]
\label{lem:majorana-gauge-covariance}
For two gauge-invariant states with one-particle covariances \(C,D\)
and Majorana covariances defined by
Eq.~\eqref{eq:majorana-correlation-definition},
\begin{equation}
 \norm{\Gamma_C-\Gamma_D}_1=4\norm{C-D}_1.
 \label{eq:majorana-gauge-norm-conversion}
\end{equation}
If both states are Gaussian, then
\begin{equation}
 \Dt(\rho_C,\rho_D)\le\norm{C-D}_1.
 \label{eq:free-fermion-trace-bound-used}
\end{equation}
\end{lemma}
\begin{proof}
Let \(\Delta=C-D\), and choose a unitary \(V\) such that
\(V\Delta V^\dagger=\diag(d_1,\ldots,d_s)\).
The change of modes \(g_j=\sum_kV_{jk}f_k\) conjugates \(\Delta\)
by \(V\) and gives an orthogonal change of Majorana coordinates.
Both trace norms in Eq.~\eqref{eq:majorana-gauge-norm-conversion}
are preserved. Direct substitution for the pair of Majoranas of mode
\(j\) now gives the difference block
\[
 2d_j\begin{pmatrix}0&1\\-1&0\end{pmatrix}.
\]
It has two singular values equal to \(2|d_j|\). Summing over modes
gives \(4\sum_j|d_j|=4\norm\Delta_1\).
For Gaussian states, Eq.~\eqref{eq:gaussian-trace-theorem} then proves
Eq.~\eqref{eq:free-fermion-trace-bound-used}.
\end{proof}

For completeness, in the interaction picture the global initial
one-particle covariance is
\[
 C_0=Q_{\mathrm{tot}}+P_S(C_S-Q)P_S,
 \qquad
 Q_{\mathrm{tot}}=\bigoplus_\alpha q_\alpha\Id_{I_\alpha}.
\]
The zero cross blocks follow from even product preparation. Since
\([Q_{\mathrm{tot}},h]=0\), conjugating by \(e^{-iht}\) and
restricting to \(S\) yields
Eq.~\eqref{eq:covariance-return-identity-stated}.
This identity does not assume that the initial system state is Gaussian.
For gauge-invariant Gaussian inputs,
\(\norm{C_S-Q}_\op\le1\), and the Schatten norm inequality gives
\[
 \Dt(\widetilde\Phi_t(\rho_S),\gS)
 \le\norm{K_t(C_S-Q)K_t^\dagger}_1
 \le\norm{K_t}_{\HS}^2.
\]
This recovers Proposition~\ref{prop:gaussian-refinement} in the
gauge-invariant case, with all covariance normalisations explicit.

\section{Exact evolution of the two-mode non-Gaussian state}
\label{app:two-mode-example}

We prove Eqs.~\eqref{eq:two-mode-output}--\eqref{eq:two-mode-connected}.
The system has two modes, the bath is tracial, and the initial state is
the product of Eq.~\eqref{eq:two-mode-input} with that bath. The return
block may be complex, and no assumption about spectral degeneracies is
needed.

\begin{proof}
Use the four system Majoranas defined in Appendix~\ref{app:fermionic-conventions}.
With that sign convention,
\[
 \parity_S=(1-2n_1)(1-2n_2)
             =-\gamma_1\gamma_2\gamma_3\gamma_4
             =\Gamma_{\{1,2,3,4\}}.
\]
The initial system difference from Gibbs is
\(\Delta=\rho_{\mathrm c}-\gS=\parity_S/4\).
Orthogonality of the Majorana basis gives
\[
 \Tr_S(\Delta\Gamma_A)=0\quad (|A|<4),\qquad
 \Tr_S(\Delta\parity_S)=1.
\]
The initial global state is even, and the quadratic unitary commutes
with total parity. Its evolved state is therefore even. Its partial
trace is even as well: conjugating the global state by system parity
has the same effect as conjugating it by bath parity, and the latter
conjugation disappears under the partial trace. In particular every
odd system moment of the output vanishes.

For completeness, consider also every even system Majorana monomial
of degree less than four. Its Heisenberg evolution is a product of at
most two linear combinations of global Majoranas. Expand this product
into system and bath factors using
Eq.~\eqref{eq:fock-factorisation}. A term with an odd number of bath factors
has zero expectation in the tracial bath state. In every term with an
even number of bath factors, the system parity strings cancel, up to
the anticommutation signs, and the remaining system product has degree
at most two. Repeated system Majoranas can only lower this degree.
Its pairing with \(\Delta\) is zero by the displayed orthogonality
relation. Thus all output moment differences of degree below four
vanish, including the normal and anomalous two-point correlations.

It remains to compute the parity moment. Write the system Majorana
evolution as
\[
 U_t^\dagger\gamma_aU_t
 =\sum_{b=1}^4(A_t)_{ab}\gamma_b+B_a,
 \qquad a=1,\ldots,4,
\]
where \(A_t\) is the real system--system Majorana block and \(B_a\)
contains bath Majoranas only. In the product defining
\(U_t^\dagger\parity_SU_t\), terms with an odd number of bath
factors again have zero bath expectation. Terms containing two or
four bath factors leave system products of degree at most two, whose
pairing with \(\Delta\) vanishes. Hence only the all-system term can
contribute to the parity difference.

In
\(\prod_{a=1}^4\sum_{b=1}^4(A_t)_{ab}\gamma_b\), terms with a repeated
index reduce to degree at most two. Terms with four distinct indices
give the coefficient
\[
 \sum_{\pi\in\mathfrak S_4}\operatorname{sgn}(\pi)
       \prod_{a=1}^4(A_t)_{a,\pi(a)}=\det A_t
\]
in front of \(\gamma_1\gamma_2\gamma_3\gamma_4\). The minus sign in
the definition of \(\parity_S\) occurs on both sides. Therefore
\[
 \Tr_S\!\left[
   \bigl(\widetilde\Phi_t(\rho_{\mathrm c})-\gS\bigr)
   \parity_S\right]=\det A_t.
\]
Here we also used that \(\gS\otimes\gB\) is the global
tracial state and is invariant under the unitary.

In grouped real Majorana coordinates, \(A_t\) is, up to a fixed
orthogonal change of coordinates,
\[
 \begin{pmatrix}
  \operatorname{Re}K_t&\operatorname{Im}K_t\\
  -\operatorname{Im}K_t&\operatorname{Re}K_t
 \end{pmatrix}.
\]
Changing over \(\bbC\) to annihilation and creation coordinates makes
this matrix similar to \(\diag(K_t,\overline{K_t})\). Hence
\[
 \det A_t=\det K_t\det\overline{K_t}=|\det K_t|^2.
\]
This argument requires no reality or symmetry condition on \(K_t\).
The complete Majorana expansion of the two-mode density matrix now
has only its identity and parity coefficients, proving the
interaction-picture formula in Eq.~\eqref{eq:two-mode-output}.
Since \([H_S,\parity_S]=0\), the free system rotation leaves that
formula unchanged. Equation~\eqref{eq:schroedinger-interaction-relation} therefore proves the same exact
density matrix in the Schr\"odinger picture.

Finally \(\parity_S\) is unitary on a four-dimensional space, so
\(\|\parity_S\|_1=4\), and
Eq.~\eqref{eq:two-mode-distance} follows. For
Eq.~\eqref{eq:two-mode-connected}, use the diagonal probabilities in
Eq.~\eqref{eq:two-mode-output}:
\[
 \langle n_1\rangle_t=\langle n_2\rangle_t=\frac12,\qquad
 \langle n_1n_2\rangle_t=\frac{1+|\det K_t|^2}{4}.
 \qedhere
\]
\end{proof}

\bibliographystyle{apsrev4-2}
\bibliography{references,references_additions}
\end{document}